\documentclass[reprint,
 superscriptaddress,
 twocolumn,
 nofootinbib,
 amsmath,
 amssymb,
 aps,
 prl,
]{revtex4-2}
\pdfoutput=1
\usepackage[utf8]{inputenc}
\usepackage{graphicx}
\usepackage[dvipsnames]{xcolor}
\usepackage[colorlinks=true,linkcolor=teal,citecolor=Maroon,urlcolor=Maroon,hypertexnames=false]{hyperref}
\usepackage{physics}
\usepackage{styles}
\newcommand{\orcid}[1]{\href{https://orcid.org/#1}{\includegraphics[width=8pt]{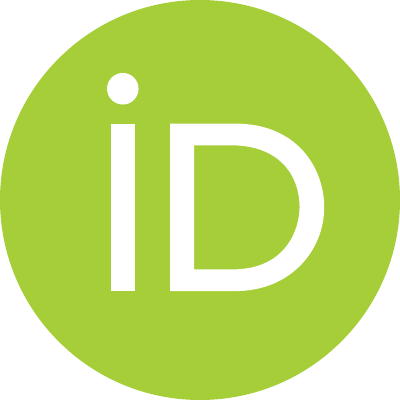}}}

\begin{document}

\title{Distance-preserving surface code lattice surgery with \texorpdfstring{$d$}{d} intermodule Bell pairs}
\author{Timo Hillmann\orcid{0000-0002-1476-0647}}
\email{timo.hillmann@rwth-aachen.de}
\thanks{These authors contributed equally.}
\affiliation{School of Physics, The University of Sydney, Sydney, New South Wales 2006, Australia}
\author{Trond Hjerpekj\o n Haug}
\email{trond.haug@chalmers.se}
\thanks{These authors contributed equally.}
\affiliation{Department of Microtechnology and Nanoscience, Chalmers University of Technology, 412 96 Gothenburg, Sweden}

\date{\today}

\begin{abstract}
Modular surface-code processors require logical interfaces that tolerate noisy quantum links without demanding an impractical supply of intermodule entanglement.
Teleporting every seam-crossing gate of a conventional distance-$d$ lattice-surgery merge preserves distance but consumes $2d-1$ Bell pairs per syndrome round.
Bell-measurement surgery lowers this cost to $d$ Bell pairs on a square layout, at the price of shortened logical paths in the detector graph.
Here we remove that penalty by embedding the interface in a dynamic surface code with degree-three, hexagonal connectivity.
Teleporting the gate on each of them therefore consumes $d$ Bell pairs per syndrome-extraction round, or $d^2$ over a $d$-round merge.
The result identifies the spacetime geometry of a modular boundary as a resource for fault-tolerant computation.
\end{abstract}

\maketitle

It is widely accepted that quantum error correction (QEC) is a crucial ingredient for achieving large-scale fault-tolerant quantum computing.
Surface codes~\cite{kitaev_fault-tolerant_2003}, in particular, combine planar connectivity with high circuit-level thresholds and efficient decoders, offering a relatively simple architecture~\cite{fowler_surface_2012}.
However, due to their low encoding rate, large devices will be necessary, which poses challenges such as fabrication variations, control, and the need for simultaneous and near-continuous calibration.
It is therefore unlikely that a fault-tolerant quantum computer based on surface codes can be built using a monolithic architecture. 
Instead, a large-scale fault-tolerant quantum computer will most likely be assembled from interconnected smaller modules.
In such modular architectures, individual modules are connected at \emph{interfaces} that exhibit elevated noise compared to the bulk region.
In particular, this will be the case if inter-modular connectivity requires teleported gates that consume shared Bell pairs for the entanglement of remote modules.
These nonlocal operations are generally slower and noisier to produce than local gates and may require distillation and routing before use.
Consequently, the number of Bell pairs consumed during a logical operation is an important architectural resource.
However, reducing the number of Bell pairs consumed is only advantageous if it is not offset by the increase of other architectural resources, such as the total number of physical qubits.

Lattice surgery provides a natural logical interface~\cite{bombin_quantum_2009, horsman_surface_2012}, yet a conventional merge crosses $2d-1$ couplers along a distance-$d$ boundary.
If each crossing is teleported, the processor must supply $2d-1$ high-fidelity Bell pairs in every syndrome-extraction round. 
It has been found that the noise at the interface can be up to an order of magnitude higher than local noise without significantly compromising the logical error rate~\cite{ramette_fault-tolerant_2024, shalby_optimized_2025}.
However, operations during the syndrome extraction circuit can propagate noise from the interface into the bulk, such that recent work has phrased mitigating these effects as an \emph{interface design problem}~\cite{shalby_optimized_2025, jacinto_network_2026}. 
In addition to noise confinement, reducing the number of consumed Bell pairs remains a distinct problem.

Bell-measurement lattice surgery utilizes Bell measurements instead of shared Bell pairs to confine the propagation to the interface region and requires only one nonlocal measurement per boundary unit cell and therefore $d$ Bell pairs per round~\cite{haug_lattice_2025}.
However, faults along the interface lead to a reduction of the fault distance of the protocol.
As a result, part of the entanglement saving is lost when the patch is enlarged to meet a target logical error rate, as a larger number of physical qubits is required.
This exposes the central question of this Letter: can an interface use only $d$ Bell pairs while retaining distance $d$?

We answer this question using a time-dynamic implementation of the same surface code.
Rather than restoring one fixed stabilizer tiling after every round, the circuit follows detecting regions from reset, through entangling gates, to measurement.
A time slice may therefore show a morphed stabilizer pattern even though the logical information and complete spacetime detector structure are preserved~\cite{mcewen_relaxing_2023,bombin_fault-tolerant_2023}.
This freedom realizes the rotated surface code on a degree-three graph without adding entangling-gate layers.
Here, it also supplies the missing geometric degree of freedom at a modular interface.

\paragraph{Morphing surface codes.--}
Morphing circuits~\cite{vasmer_morphing_2022, mcewen_relaxing_2023, shaw_lowering_2025} perform syndrome extraction by periodically transforming the code itself, rather than measuring the stabilizers of a fixed code with external ancillas.
An appropriate way to understand morphing circuits is through the evolution of the instantaneous stabilizer group (ISG) during the syndrome extraction round.
Let $\mathcal{S}_{\mathrm{mid}}$ denote the ISG of the \emph{mid-cycle} code, that is, the code in which data and auxiliary qubits together form a larger code.
A subset of stabilizers $\{S_1, \dots, S_m \} \subset \mathcal{S}_{\mathrm{mid}}$ can be measured in parallel if there exists a Clifford circuit $C$ such that 
\begin{align}
    C^{-1} S_i C = P_i,
\end{align}
where the $P_i$ are single-qubit Pauli operators with support on distinct qubits.
We refer to this step as \emph{contracting} the set of stabilizers $\{S_1, \dots, S_m \}$.
Furthermore, as they become single-qubit stabilizers, they can be measured directly.
This keeps the number of encoded qubits unchanged, as for every removed stabilizer there is one physical degree of freedom removed.
Under the same Clifford circuit evolution, the remaining stabilizers of the mid-cycle code evolve into the stabilizer group $\mathcal{S}_{\mathrm{end}}$ forming the \emph{end-cycle} code.
Upon resetting the measured qubits and applying the inverse Clifford circuit $C^{-1}$, the end-cycle code returns to the mid-cycle code.
From here, a different set of stabilizers can be contracted in the next round. 

\begin{figure}[t]
    \centering
    \includegraphics{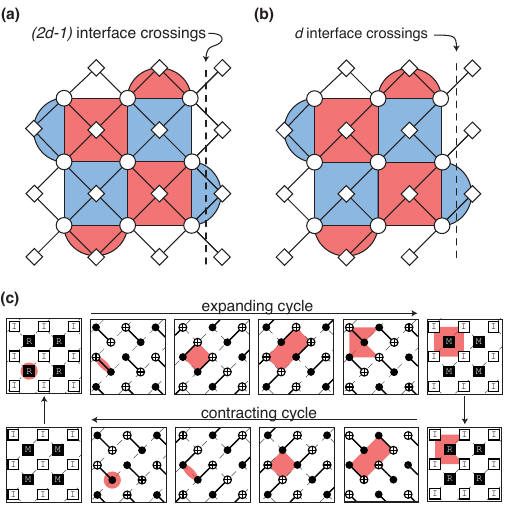}
    \caption{\textbf{Construction.}
    \textbf{(a)} Conventional four-coupler rotated surface code. A cut along the interface crosses $2d-1$ couplers.
    \textbf{(b)} Dynamic three-coupler layout obtained from the morphing protocol. A cut along the interface only crosses $d$ couplers.
    \textbf{(c)} The two complementary morphing rounds forming one period. Each $M$ terminates a contracting detecting region and each $R$ starts an expanding one, with $I$ denoting idling qubits.
    }
    \label{fig:protocol_overview}
\end{figure}

For the surface code, the morphing circuit has a simple geometric realization. 
For a rotated surface code on $d^2$ data qubits, the mid-cycle ISG is that of a surface code on the unrotated lattice formed by all $2d^2-1$ data and auxiliary qubits.
The weight-four stabilizer of the unrotated surface code can be contracted through three two-qubit gates arranged in two folds, with the first fold reducing its weight from four to two.
Because neighboring stabilizers overlap on two qubits, the same operation expands the neighboring weight-four stabilizer to weight six.
The second fold contracts the weight-two stabilizer to weight one while transforming the overlapping weight-six stabilizer to weight five, which reduces to the weight-four rotated surface code stabilizer after the measurement.
In particular, a single contraction measures half of the X- and Z-type stabilizers of the mid-cycle code. 
Since the complementary half was freshly initialized by the preceding expansion, each outcome reveals the eigenvalue of one rotated-surface-code stabilizer, so one expansion followed by one contraction constitutes a full syndrome-extraction round. 
In the following round, the circuit is reversed, exchanging the contracting and expanding sets, so the circuit has a period of two rounds;  see \sfigref{fig:protocol_overview}{c}.

Notably, the two complementary schedules to measure all mid-cycle stabilizers share the coupler used in the final folding step.
Their union therefore only requires degree-three connectivity such that the surface code can be realized on a hexagonal lattice~\cite{mcewen_relaxing_2023}.
This connectivity reduction directly lowers the interface crossings in a modular architecture from $2d -1$ to $d$, see also \sfigref{fig:protocol_overview}{a} and \sfigref{fig:protocol_overview}{b}.
Each of these $d$ interface couplers hosts a single two-qubit gate per round. 
If every gate at the interface is teleported, the interface therefore consumes only $d$ pre-shared Bell pairs per syndrome-extraction round.

\paragraph{Lattice surgery.--}
Lattice surgery~\cite{bombin_quantum_2009, horsman_surface_2012} measures a joint logical Pauli operator whose parity can be recovered from a product of low-weight stabilizer measurements.
For the $\overline X_1\overline X_2$ measurement in the surface code considered here, 
this is achieved by measuring stabilizers along the boundaries of two separate surface code patches which are joined through this measurement.
Although the individual outcomes of these newly introduced stabilizers are not fixed, their product gives the eigenvalue of $\overline X_1\overline X_2$.
The merged code is maintained for $d$ syndrome-extraction rounds so that the time-like distance of the protocol is $d$~\cite{hillmann_single-shot_2025} and the parity of logical measurement can be fault-tolerantly determined.
After $d$ rounds, the patches can be split by stopping to measure the joined stabilizers at the interface.

In a modular architecture, all bulk stabilizer measurements remain local to their respective modules, while only the stabilizers crossing the surgery interface require nonlocal operations.  
Consequently, noise associated with the quantum interconnect is confined to a narrow seam between otherwise independently error-corrected patches~\cite{ramette_fault-tolerant_2024, sinclair_fault-tolerant_2025}.
In our construction, we use pre-shared entanglement via Bell pairs and implement each seam-crossing CNOT of the morphing circuit, namely the final-fold gate on each of the $d$ interface couplers, by gate teleportation.

\begin{figure}[!b]
    \centering
    \includegraphics{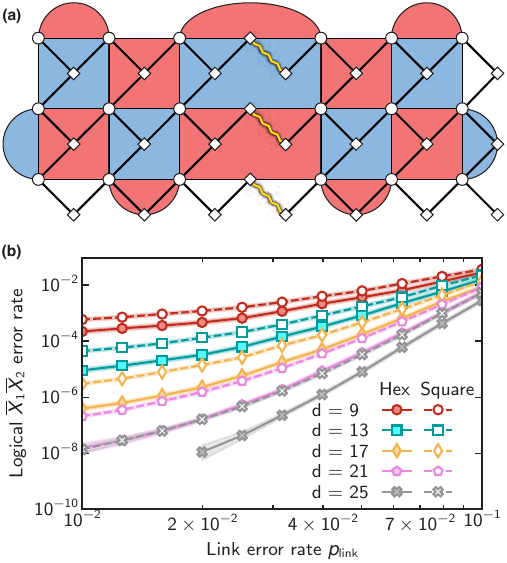}
    \caption{\textbf{Lattice surgery results.}
    (\textbf{a}) During the merge operation of the two remote surface code patches, stabilizers along the interface are measured via teleported CNOTs, which consume $d$ pre-shared Bell pairs (yellow wiggly lines) per syndrome round for a distance-$d$ code.
    (\textbf{b})
    Logical $\overline X_1\overline X_2$ failure probability for hexagonal (solid) and square Bell-measurement (dashed) layouts at $p_{\mathrm{bulk}}=10^{-3}$. Both use $d$ Bell pairs per round and independent $X/Z$ matching.
    }
    \label{fig:lattice_surgery_results}
\end{figure}

\paragraph{Error model.--}
We follow the standard circuit-level noise model in which ideal single-qubit gates are followed by a uniformly random non-identity Pauli error with probability $p_1$, ideal two-qubit gates are followed by a uniformly random non-identity two-qubit Pauli error with probability $p_2$, and preparation and measurement outcomes are flipped with probability $p_{\mathrm{flip}}$.
Throughout the manuscript, we assume $p_1 = p_2 = p_{\mathrm{flip}} = p_{\mathrm{bulk}}$.
In all our simulations we fix $p_{\mathrm{bulk}} = 10^{-3}$.
Along the interface, ideal Bell-state preparation is followed by a two-qubit depolarizing channel of strength $p_{\mathrm{link}}$, see also \sfigref{fig:lattice_surgery_results}{a}.

\paragraph{Fault distance.--}
Teleported gates along the seam produce the same classes of effective Pauli faults as local gates.
We therefore expect that teleporting the CNOT gates does not change the noise model on the interface compared to the bulk in a fundamental way, apart from elevating probabilities.
Thus, we expect the fault distance of the protocol not to be reduced compared to the bulk.
To verify this intuition, we numerically search for any graph-like error
that flips $\overline X_1\overline X_2$ without producing a syndrome and compare it to the protocol of Ref.~\cite{haug_lattice_2025}.
Searching for graph-like errors is sufficient here, as after the decomposition of the detector error model, an elementary Pauli fault contributes at most one graph-like edge in either syndrome sector.
In particular, a Pauli-$Y$ decomposes into independent $X$- and $Z$-sector components; however, within each sector the weight is preserved.
For odd distances $3 \leq d \leq 25$, the results are summarized in \tabref{tab:fault_distances}.
Empirically, we find that compared to the bulk distance $d$, the distances are
\begin{equation}
    d^{\mathrm{hex}}=d,
    \qquad
    d^{\mathrm{sq}}=\left\lfloor\frac{3d+2}{4}\right\rfloor .
    \label{eq:graph_distance}
\end{equation}
We note that the protocol of Ref.~\cite{haug_lattice_2025} is not distance-preserving, as it does not use teleported CNOT gates between the modules but instead evenly splits the weight-four stabilizer between both boundaries, which requires only $d$ Bell pairs per round.
However, this leads to damaging hook errors that reduce the distance to $d/2$.
Instead, the distance scaling reported in Eq.~\eqref{eq:graph_distance} is achieved by reversing the syndrome extraction cycle every second round, see Ref.~\cite{haug_lattice_2025} for details.
We note that asymmetry in the stabilizer split has been a design consideration in Ref.~\cite{shalby_optimized_2025} for the square layout surface code.
In our construction based on the hexagonal layout, this asymmetry naturally appears from the reduced connectivity requirements.

\begin{table}[!t]
    \caption{Fault distances of the lattice surgery protocol. $d^{\mathrm{sq}}$ and $d^{\mathrm{hex}}$ denote the fault distances of the protocol of Ref.~\cite{haug_lattice_2025} and of our protocol on the hexagonal layout, respectively.
    }
    \begin{center}
    \begin{ruledtabular}
    \begin{tabular}{c|cc@{\qquad}c|cc}
    $d$ & $d^{\mathrm{sq}}$ & $d^{\mathrm{hex}}$
    & $d$ & $d^{\mathrm{sq}}$ & $d^{\mathrm{hex}}$ \\ 
    \hline %
    3 & 2 & 3 & 15 & 11 & 15 \\
    5 & 4 & 5 & 17 & 13 & 17 \\
    7 & 5 & 7 & 19 & 14 & 19 \\
    9 & 7 & 9 & 21 & 16 & 21 \\
    11 & 8 & 11 & 23 & 17 & 23 \\
    13 & 10 & 13 & 25 & 19 & 25
    \end{tabular}
    \end{ruledtabular}
    \end{center}
    \label{tab:fault_distances}
\end{table}

\paragraph{Numerical results.--}
To assess the performance of the proposed protocol, we simulate the merge and split operations using \textsc{stim}~\cite{gidney_stim_2021} and decode with \textsc{PyMatching}~\cite{higgott_pymatching_2022,higgott_sparse_2025}.
In all our simulations we fix $p_{\mathrm{bulk}} = 10^{-3}$.
In particular, we simulate initialization in the logical product state $\ket{\overline{+}}\ket{\overline{+}}$, $d$ merge rounds, a split, and one noisy extraction round before measurement of all qubits.
In \sfigref{fig:lattice_surgery_results}{b} we compare our scheme against the state-of-the-art proposal of Ref.~\cite{haug_lattice_2025}, showing that at the same resource cost of $d$ Bell pairs per syndrome round, lattice surgery on the hexagonal layout significantly outperforms the previous proposal.
This is especially apparent in the case of large distances.
For example, the $d=25$ scheme of Ref.~\cite{haug_lattice_2025} performs identically to the proposed $d=21$ scheme, reducing resource costs further.
Over the $d$ merge rounds, both protocols consume $d^2$ Bell pairs in total.
We note that the improvement in performance is not due to an overall improvement of the bulk performance due to the reduced connectivity, as surface codes on the hexagonal and square layouts have approximately equal memory error rates~\cite{mcewen_relaxing_2023}.
Thus, the observed lattice surgery improvements can be attributed to the interface geometry.

\paragraph{Conclusion.--}
We have presented a distance-preserving method to achieve remote surface code lattice surgery requiring only $d$ intermodule Bell pairs per syndrome extraction round.
This is achieved by realizing the surface code in a dynamic way with degree-three connectivity on a hexagonal layout.
More broadly, our approach emphasizes that the design of fault-tolerant operations should not simply happen on the static code, but should take into account the space-time dynamics that are available.

Furthermore, our results are in some sense complementary to those of Ref.~\cite{low_denser_2026} who design a denser planar surface code on the hexagonal layout, as it allows for padding-free lattice surgery and an optimized patch density in a monolithic architecture. 

We note that our simulations assume a Pauli noise model while remote lattice surgery typically utilizes photonic links that can experience errors beyond the ones considered here, such as leakage and photon loss.
More generally, while our construction significantly reduces the required Bell pairs per round, they remain a non-deterministic resource. 
It is thus interesting to consider extensions of dropout compilation schemes~\cite{debroy_luci_2025, leroux_snakes_2025,wolanski_automated_2025} that can handle missing Bell pairs and investigate their influence on the fault distance of these protocols. 
It is imaginable, under further space-time trade-offs, that one can get away with on average $< d$ Bell pairs per syndrome round using these techniques. 
However, generally they will require dynamic real-time circuit reconfiguration within a syndrome round instead of the offline, static-defect recompilations described in Refs.~\cite{debroy_luci_2025, leroux_snakes_2025,wolanski_automated_2025}.

\paragraph{Acknowledgements.--} 
T.~H.~acknowledges support from Defence Science and Technologies Group (DSTG) and Advanced Strategic Capabilities Accelerator (ASCA) through its Emerging and Disruptive Technologies (EDT) Program.

\end{document}